\documentclass[%
 reprint,
superscriptaddress,
amsmath,amssymb,
aps]{revtex4-2}

\usepackage{graphicx}
\usepackage{float}
\usepackage{dcolumn}
\usepackage{bm}
\usepackage{physics}
\usepackage{xcolor}
\usepackage{siunitx}
\usepackage{multirow}
\usepackage{ulem}
\usepackage{comment}
\usepackage{xcolor}
\usepackage{endnotes}
\date{November 2025}
\definecolor{bl}{rgb}{0, .1, .6}
\usepackage[colorlinks=true, citecolor = bl, linkcolor = bl, urlcolor=bl, pdfborder={0 0 0}]{hyperref}

\DeclareSIUnit\gauss{G}

\usepackage{xcolor}

\begin{document}
	\title{
    %Polarization-Engineered Triple-Magic Trapping condition of $^{164}$Dy\\
    %Using polarization control to establish multi-lines magic condition in ultracold atoms\\
    %Simultaneous control over two atomic transitions via polarization engineering
    Simultaneous magic trapping for two atomic transitions via polarization engineering
    }    

    \author{P. Sekhar}
	\affiliation{Dipartimento di Fisica e Astronomia, Universit\`a degli Studi di Firenze, Via G. Sansone 1, 50019 Sesto Fiorentino, Italy}   
    \affiliation{European Laboratory for Nonlinear Spectroscopy (LENS), Via N. Carrara 1, 50019 Sesto Fiorentino, Italy}
    \author{È. Solé Cardona}
    \affiliation{Dipartimento di Fisica e Astronomia, Universit\`a degli Studi di Firenze, Via G. Sansone 1, 50019 Sesto Fiorentino, Italy}   
    \affiliation{European Laboratory for Nonlinear Spectroscopy (LENS), Via N. Carrara 1, 50019 Sesto Fiorentino, Italy}
    \author{N. Antolini}
    \affiliation{Istituto Nazionale di Ottica, Consiglio Nazionale delle Ricerche (CNR-INO), Via Moruzzi 1, 56124 Pisa, Italy}
    \affiliation{European Laboratory for Nonlinear Spectroscopy (LENS), Via N. Carrara 1, 50019 Sesto Fiorentino, Italy}
    \author{A. Fioretti}
    \affiliation{Istituto Nazionale di Ottica, Consiglio Nazionale delle Ricerche (CNR-INO), Via Moruzzi 1, 56124 Pisa, Italy}
    \author{C. Gabbanini}
    \affiliation{Istituto Nazionale di Ottica, Consiglio Nazionale delle Ricerche (CNR-INO), Via Moruzzi 1, 56124 Pisa, Italy}
    \author{M. Lepers}
    \affiliation{Universit\'e Bourgogne Europe, CNRS, Laboratoire Interdisciplinaire Carnot de Bourgogne ICB UMR 6303, 21000 Dijon, France}

    \author{G. Modugno}
    \affiliation{Dipartimento di Fisica e Astronomia, Universit\`a degli Studi di Firenze, Via G. Sansone 1, 50019 Sesto Fiorentino, Italy}   
    \affiliation{European Laboratory for Nonlinear Spectroscopy (LENS), Via N. Carrara 1, 50019 Sesto Fiorentino, Italy}
    \affiliation{Istituto Nazionale di Ottica, Consiglio Nazionale delle Ricerche (CNR-INO), Via N. Carrara 1, 50019 Sesto Fiorentino, Italy}
    \author{P. Lombardi}
    \email{lombardi@lens.unifi.it}
    \affiliation{Istituto Nazionale di Ottica, Consiglio Nazionale delle Ricerche (CNR-INO), Via N. Carrara 1, 50019 Sesto Fiorentino, Italy}
    \affiliation{European Laboratory for Nonlinear Spectroscopy (LENS), Via N. Carrara 1, 50019 Sesto Fiorentino, Italy}
    \author{G. Ferioli}
    \email{ferioli@lens.unifi.it}
    \affiliation{Dipartimento di Fisica e Astronomia, Universit\`a degli Studi di Firenze, Via G. Sansone 1, 50019 Sesto Fiorentino, Italy}
    \affiliation{European Laboratory for Nonlinear Spectroscopy (LENS), Via N. Carrara 1, 50019 Sesto Fiorentino, Italy}

\date{\today}
\begin{abstract}
Magic trapping conditions, in which optical transitions become insensitive to the trapping-light intensity, are essential for the coherent manipulation of neutral atoms. Extending these conditions to multiple electronic states typically requires a careful choice of the trapping wavelength, imposing significant constraints on experimental implementations. Here, we demonstrate polarization-controlled triple-magic trapping of dysprosium in an optical dipole trap operating at 1064 nm. We independently characterize the scalar, vector, and tensor polarizabilities of the two excited states addressed by the narrow \SI{626}{\nano\meter} and ultranarrow \SI{741}{\nano\meter} transitions. By combining control over the trapping-light ellipticity and the orientation of the quantization axis, we identify and experimentally realize a configuration in which both transitions are simultaneously insensitive to the trapping intensity. The observed triple-magic condition is quantitatively predicted from the independently measured polarizabilities, without the introduction of additional adjustable parameters. Our results establish a versatile approach to multi-transition magic trapping based on polarization engineering rather than magic-wavelength selection, opening new possibilities for state-insensitive confinement, narrow-line cooling, and optical control of lanthanide atoms.
\end{abstract}
\maketitle

\section{Introduction}
\label{sec:intro}
Optical trapping is a fundamental tool for neutral-atom quantum technologies. Beyond the conventional control of trap intensity and geometry, light polarization offers a largely unexplored degree of freedom to tailor optical potentials and engineer new trapping conditions. Polarization engineering has already enabled spin-dependent transport in optical lattices \cite{robens2017low}, tunable tune-out conditions \cite{Kao:17, journeaux26determination, hohn26determination}, magic trapping for narrow-line cooling and imaging \cite{cooper2018alkaline, bloch2023trapping, grun2024optical}, enhanced coherence of molecular rotational states \cite{Park2023} and even subwavelength control of atomic confinement \cite{du2024atomic}. More recently, the demonstration of local polarization control in optical tweezer arrays \cite{sun26lcoal} has further highlighted its potential as a versatile resource for quantum control.

Here, we demonstrate that polarization %control 
can also be used to achieve simultaneous magic trapping %trapping of 
condition for
multiple optical transitions, opening new possibilities for multilevel coherent manipulation. While conventional magic trapping involves two electronic states experiencing the same optical potential, we extend this concept to two transitions sharing a common ground state, achieving identical trapping potentials for three electronic states. Unlike previous triple-magic implementations, which rely on carefully selected trapping wavelengths \cite{ammenwerth2025realization,determination26hohn}, our approach exploits the combined control over the trapping-light ellipticity and the magnetic-field orientation to tune the %relative contributions of vector and tensor polarizabilities,
vector and tensor contributions of the polarizabilities,
enabling triple-magic trapping without relying on a specifically selected magic wavelength. %This strategy is general, a
Although particularly promising for lanthanide atoms, whose complex electronic structure can give rise to sizable and strongly state-dependent vector and tensor polarizabilities, this strategy can be applied to other atomic species with sizable anisotropic polarizability.\\ 
To demonstrate this flexibility, we implement the approach in $^{164}$Dy using a conventional optical trap at \SI{1064}{\nano\meter}, addressing two commonly used narrow optical transitions at \SI{626}{\nano\meter} ($\Gamma_{626}\simeq 2\pi \times \SI{135}{\kilo\Hz}$) and \SI{741} {\nano\meter} ($\Gamma_{741}\simeq 2\pi \times \SI{1.8}{\kilo\Hz}$). We determine the scalar, vector, and tensor polarizabilities of both excited states, providing the first complete characterization of the \SI{741}{\nano\meter} excited state at this trapping wavelength and extending previous measurements on the \SI{626}{\nano\meter} transition. We identify a previously unreported magic condition for the ultranarrow \SI{741}{\nano\meter} transition and experimentally demonstrate a triple-magic configuration, quantitatively predicted from the independently measured polarizabilities without additional adjustable parameters. Our results establish polarization engineering as a versatile strategy for multi-transition quantum control, opening new avenues for in-trap narrow-line laser cooling \cite{biagioni2025narrow} and coherent optical manipulation.

\section{Experimental setup }
\label{sec:setup}
%Similarly to other platforms \cite{jin2023two, bloch2024anisotropic} and as already detailed in \cite{ferioli26high}, %our experiment employs 
%our atomic source is based on
%a 2D magneto-optical trap (MOT) operating on the broad \SI{421}{\nano\meter} transition of Dy, with $\Gamma_{421}\simeq 2\pi \times \SI{32}{\mega\Hz}$%, as an atomic sourc. 
Our experimental platform uses a 2D magneto-optical trap (MOT) operating on the broad \SI{421}{\nano\meter} transition ($\Gamma_{421}\simeq 2\pi \times \SI{32}{\mega\Hz}$) as a cold atomic source of $^{164}$Dy \cite{jin2023two, bloch2024anisotropic,ferioli26high}. The atoms are subsequently transferred to the science chamber using a push beam operating on the blue side of the intercombination transition at \SI{626}{\nano\meter} and they are captured in a five-beam 3D MOT operating on the same line.

During the loading stage, the saturation parameter is set to 450 (resp.~42) for the horizontal (resp.~vertical) beams, while the detuning from resonance is set to $-22.5\Gamma_{626}$ (resp.~$-15.1\Gamma_{626}$). Under these conditions, we load approximately $6\times 10^7$ atoms
in \SI{6}{\second}. The MOT is then compressed over \SI{150}{\milli\second} by gradually reducing the beam intensities to 0.06 (resp.~0.11) saturation parameter and  the detuning to $-2.1$ (resp.~$-2.3$) $\Gamma_{626}$. At the end of this sweep, the atomic cloud reaches a typical temperature of \SI{10}{\micro\kelvin}. 

The sample is then loaded into a far-detuned optical dipole trap operating at \SI{1064}{\nano\meter}, with a beam waist of \SI{24\pm 2}{\micro\meter} and optical power of \SI{17}{W}. The position of the trapping beam is spatially modulated along one direction using an acousto-optic deflector at a frequency of \SI{5}{\kilo\hertz}, over a total range of approximately \SI{90}{\micro\meter}. This scheme offers several advantages. First, the spatial modulation increases the effective trapping volume, thereby allowing a larger number of atoms to be captured \cite{hetzel2025all, duerbeck2026dipolarbosebosemixturedysprosium}. At the same time, the ability to dynamically modify the trap geometry provides a means of controlling the trapping frequencies and, consequently, optimizing the evaporation rate \cite{rapid2016roy}. Finally, the choice of the modulation frequency is also beneficial for laser cooling in the optical trap. In fact, the modulation frequency of \SI{5}{\kilo\hertz} is sufficiently larger than the trapping frequency in the absence of modulation, resulting in an effective spatial averaging of the trapping potential \cite{Henderson_2009}. At the same time, the modulation frequency remains much smaller than the characteristic frequency of the laser-cooling dynamics, mitigating the detrimental effects of the light shifts and enabling efficient cooling directly in the optical trap. Indeed, the final temperature is comparable to that achieved in the MOT (\SI{10}{\micro\kelvin}). Under optimized conditions, we load approximately $4\times10^6$ atoms in \SI{160}{\milli\second}, while maintaining the MOT beams at the same settings used at the end of the compression stage. Since the loading efficiency is generally affected by polarization-dependent light shifts, the modulated trap also exhibits a much weaker dependence of the loading efficiency on the trap polarization compared to the unmodulated configuration \cite{SM}. The atomic sample used for spectroscopy is prepared by switching off in \SI{110}{\milli\second} the trap modulation while simultaneously reducing the total trapping power from \SI{17}{W} to a target value. This procedure results in a cloud of approximately $1\times10^6$ atoms at a temperature of \SI{34}{\micro\kelvin}.

Frequency stabilization for the three resonant wavelengths is achieved using optical cavity references. The \SI{626}{\nano\meter} light is directly locked to an Ultra Low Expansion cavity with \SI{100}{\kilo\hertz} linewidth, providing absolute stability at the \SI{10}{\kilo\hertz}-level. The \SI{421}{\nano\meter} and \SI{741}{\nano\meter} lasers are frequency-referenced to the \SI{626}{\nano\meter} laser via a transfer cavity, yielding an absolute frequency stability of approximately \SI{0.5}{\mega\hertz}, which is sufficient for the purposes of this work.

\section{Polarizability measurements 
%Dynamical tensor and vector polarizability and related magic conditions
}
\label{sec:IR}
\subsection{General theory}
The interaction of an atom with an off-resonant optical field gives rise to an AC Stark shift that can be expressed in terms of the dynamic polarizability of the atomic state. For an atom in the state $|a\rangle=|J^a,m_{J^a}\rangle$, subject to a laser field of angular frequency $\omega$ and local intensity $I(\mathbf{r})$, the optical potential is given by
\begin{equation}
U^a(\mathbf{r}) =
-\frac{I(\mathbf{r})}{2\epsilon_0 c}\,
\alpha^a(\omega),
\label{eq:lightshift}
\end{equation}
where $\epsilon_0$ is the vacuum permittivity and $c$ is the speed of light. Here, $\alpha^a$ denotes the effective polarizability, which characterizes the response of the atom to the applied electric field. Although often treated as a scalar quantity, the polarizability of atoms with complex electronic structures is more generally described by a tensor that can be decomposed into scalar, vector, and rank-2 tensor contributions. The vector component accounts for the coupling between the light ellipticity and the atomic angular momentum, acting as an effective magnetic field. The tensor component describes the anisotropic response of the electronic distribution, introducing a dependence on the relative orientation between the light polarization and the atomic quantization axis.

%\gf{\sout{Dysprosium, with its open 4f shell and large electronic angular momentum, exhibits a pronounced polarization dependence of its polarizability even in the ground state }}\cite{bloch2024anisotropic, journeaux26determination}.

With the quantization axis defined by an external magnetic field, the effective polarizability can be written as
\begin{align}
\alpha^a(\omega) = {}&
\alpha^a_S(\omega)
+
\frac{m_{J^a}}{2J^a}
\mathcal{V}\,\alpha^a_V(\omega)
\nonumber\\
&+
\frac{3m_{J^a}^2-J^a(J^a+1)}
{J^a(2J^a-1)}
\mathcal{T}\,\alpha^a_T(\omega),
\label{eq:polarizability}
\end{align}
where the geometrical factors are defined as
\begin{equation}
\mathcal{V} =
-i(\boldsymbol{\epsilon}^{*}\times
\boldsymbol{\epsilon})\cdot\hat{\mathbf{b}},
\qquad
\mathcal{T} =
\frac{3|\boldsymbol{\epsilon}\cdot
\hat{\mathbf{b}}|^2-1}{2}.
\label{eq:fielsdDep}
\end{equation}
Here, $\boldsymbol{\epsilon}$ is the normalized complex polarization vector and $\hat{\mathbf{b}} = \mathbf{B}/|\mathbf{B}|$ is the unit vector along the quantization axis.

The scalar contribution is independent of both the Zeeman sublevel and the light polarization, whereas the vector and tensor contributions depend on the angular momentum projection and the polarization geometry. Consequently, different electronic states and Zeeman sublevels can experience different optical potentials.

For a Gaussian trapping beam with optical power $P$ and waist $w_0$, the peak intensity is $I_0=2P/(\pi w_0^2)$. The optical potential at the trap center is therefore
\begin{equation}
U^a(0) =
-\frac{P}{\pi\epsilon_0 c w_0^2}
\alpha^a(\omega).
\label{eq:trapdepth}
\end{equation}

The effect of the optical trap on a transition between a ground state $|g\rangle$ and an excited state $|e\rangle$ is to induce a differential light shift $\Delta\nu$, determined by the difference in their polarizabilities. At the trap center, this shift is given by:
\begin{equation}
\Delta\nu =
\frac{U^e(0)-U^g(0)}{h}
=
-\frac{P}{\pi\epsilon_0 c h w_0^2}
\Delta\alpha,
\label{eq:differentialshift}
\end{equation}
where $\Delta\alpha=\alpha^e-\alpha^g$ is the differential polarizability. Thus, by measuring the trap-induced frequency shift and independently determining the trapping beam waist and optical power, the differential polarizability can be directly extracted.

In general, light-shift and Zeeman Hamiltonians do not commute. Under our experimental conditions, however, the Zeeman splitting %, on the order of tens of MHz, is significantly larger than the measured light shifts, which are typically on the order of MHz. 
is kept on the order of tens of MHz, hence significantly larger than the measured light shifts, typically on the order of MHz.
The eigenstates of the total Hamiltonian therefore remain close to the bare Zeeman states, allowing the trapping-light effect to be treated within first-order perturbation theory.

Throughout this work, we will consider a trapping light propagating along $\hat{\mathbf{z}}$ (where
$(\hat{\mathbf{x}},\hat{\mathbf{y}},\hat{\mathbf{z}})$
form a right-handed coordinate system) with either a linear or elliptical polarization. In the first case, the polarization state is parametrized by the angle $\varphi$ as
\begin{equation}
   \boldsymbol{\epsilon_{\textbf{Lin}}}(\varphi)=
\cos(\varphi)\hat{\mathbf{y}}
+\sin(\varphi)\hat{\mathbf{x}},
\label{Eq:polLin}
\end{equation}
while in the second case, by the angle $\phi$ as
\begin{equation}
   \boldsymbol{\epsilon}(\phi)=
\cos\left(\frac{\phi}{2}+\frac{\pi}{4}\right)\hat{\mathbf{x}}
-i\sin\left(\frac{\phi}{2}+\frac{\pi}{4}\right)\hat{\mathbf{y}}.
\label{Eq:polElipt}
\end{equation}
We adopt the field convention $\mathbf{E}(z,t)=\mathrm{Re}[E_0\boldsymbol{\epsilon}e^{i(kz-\omega t)}]$.
With this definition, $\phi=0$ and $\phi=\pi$
correspond to circular polarizations driving $\sigma^-$
and $\sigma^+$ transitions, respectively, when the quantization axis points along the beam
propagation direction. Linear polarizations along $\hat{\mathbf{y}}$
and $\hat{\mathbf{x}}$ are obtained for $\phi=\pi/2$
and $\phi=3\pi/2$, respectively. Experimentally, we infer the value of $\varphi$ and $\phi$ by measuring the polarization of the trapping light using a commercially available polarimeter.

Our apparatus features two independently controlled pairs of magnetic-field coils, generating bias fields along the vertical direction ($\hat{\mathbf{y}}$) and the propagation axis of the trapping beam ($\hat{\mathbf{z}}$). Combining the two together we can rotate the quantization axis in the z-y plane, i.e.
\begin{equation}
    \mathbf{b}(\theta_B)= \cos(\theta_B)\hat{\mathbf{z}}+\sin(\theta_B)\hat{\mathbf{y}}.
    \label{eq:Bfield}
\end{equation}
To measure the light shift, we illuminate the atomic cloud with near-resonant probe light and record the number of atoms lost from the trap as a function of the probe frequency. Representative loss spectra are shown in Fig.\,\ref{fig:figV}(a). 
The probe light contains all three polarization components relative to the quantization axis, allowing us to resolve the transitions driven by $\sigma^+$, $\sigma^-$, and $\pi$ excitation. Throughout this work, we focus on the $\sigma^-$ transition connecting stretched states. The initial atomic cloud is in fact spin polarized during the compressed MOT stage and it is prepared in the $\ket{J=8, m_J=-8}$ state. When the experimental geometry allows, state-selective excitation is achieved by propagating the probe along the quantization axis and choosing the appropriate circular polarization. This ensures a well-defined differential light shift for the addressed transition.

Considering $m_J=-J$ for both the ground and excited states, Eq.\,\ref{eq:polarizability} reduces to:
\begin{equation}
 \alpha^a(\omega) = \alpha^a_S(\omega)
-\frac{1}{2}
\mathcal{V}\,\alpha^a_V(\omega)
%\nonumber
+
\mathcal{T}\,\alpha^a_T(\omega)
\label{eq:polStretch}
\end{equation} where $\mathcal{V}$ and $\mathcal{T}$ are defined in eq.\ref{eq:fielsdDep}.

\subsection{Vector polarizability}
We first characterize the vector component of the polarizability $\alpha_V$. In the main text we will focus mainly on the experimental results for the \SI{741}{\nano\meter} transition, which, to the best of our knowledge, have not been reported previously. The corresponding measurements for the \SI{626}{\nano\meter} transition are presented in the Supplemental Material \cite{SM}.

\begin{figure}[!htbp]
\includegraphics[width=1\linewidth]{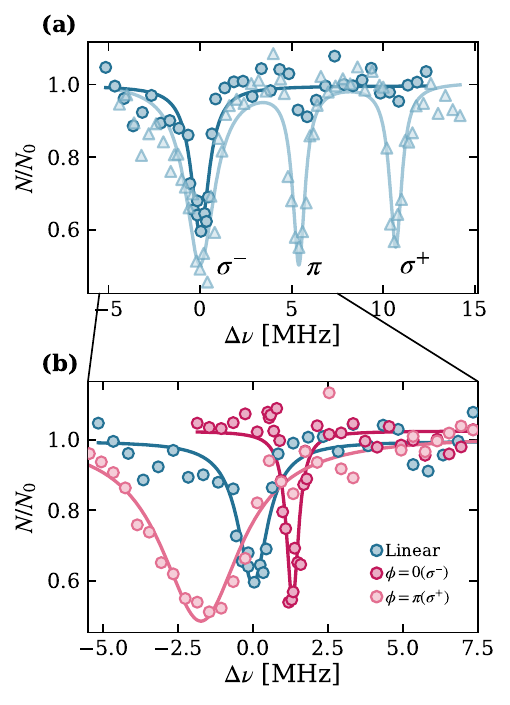}
\caption{\textbf{Vector polarizability: }(a) Representative loss spectra obtained with a probe
containing all three polarization components (triangles)
and with a state-selective $\sigma^-$-polarized probe
(circles). (b) Light shifts measured for the two opposite circular polarizations of the trapping light ($\phi=0$ and $\phi=\pi$), compared with the linearly polarized case. In all the measurements the power of the trap is set to \SI{5}{W}.}
\label{fig:figV}
\end{figure}
%to measure blabla

To measure the vector polarizability, after the dipole trap loading stage, we adiabatically ramp %a 
and rotate the bias magnetic field to a final value of 3G, oriented along the propagation direction of the trapping beam ($\boldsymbol{b}=\hat{\mathbf{z}}$, $\theta_B = 0$), and set the trapping light to circular polarization ($\phi=0$ and $\phi = \pi$). 
%In this geometry, $\mathcal{V}=\pm 1$ for the two opposite circular polarizations, while $\mathcal{T}=-1/2$. The corresponding polarizabilities are therefore
%\begin{equation}
%\begin{aligned}
%\alpha_{\mathrm{RCP}} &= \alpha_S - \frac{1}{2}\alpha_T
%- \frac{1}{2}\alpha_V, \
%\alpha_{\mathrm{LCP}} = \alpha_S - \frac{1}{2}\alpha_T
%+ \frac{1}{2}\alpha_V.
%\end{aligned}
%\label{eq:differentialshiftCirc}
%\end{equation}
%\sout{Here, RCP (LCP) denotes right- (left-) circularly polarized light, driving $\sigma^+$ ($\sigma^-$) transitions when the quantization axis is aligned with the beam propagation direction.}
In this geometry, $\mathcal{V}=-1$ for $\phi=0$ and 
$\mathcal{V}=+1$ for $\phi=\pi$, while $\mathcal{T}=-1/2$ 
for both polarizations. %For negatively stretched states  ($m_J=-J$), the state-dependent prefactors of the vector and tensor contributions in Eq.\,\eqref{eq:polarizability} reduce to $-1/2$ and $1$, respectively. We therefore obtain:
Thus Eq.\,\ref{eq:polStretch} can be further simplified to:
\begin{equation}
\begin{aligned}
    \alpha(\phi=0)   &= \alpha_S - \frac{1}{2}\alpha_T
                                  + \frac{1}{2}\alpha_V, \\
    \alpha(\phi=\pi) &= \alpha_S - \frac{1}{2}\alpha_T
                                  - \frac{1}{2}\alpha_V.
\end{aligned}
\label{eq:differentialshiftCirc}
\end{equation}

Therefore, reversing the helicity of the trapping light
changes the sign of the vector contribution, while leaving the scalar and tensor contributions unchanged. The difference between the light shifts measured for the two opposite circular polarizations directly yields the differential vector polarizability,
\begin{equation}
    \Delta\alpha_V =
    -\frac{\pi\epsilon_0 c h w_0^2}{P}
    \left[\Delta\nu(\phi=0)-\Delta\nu(\phi=\pi)\right],
    \label{eq:differential_vector_polarizability}
\end{equation}
where $\Delta\alpha_V=\alpha_V^e-\alpha_V^g$.

The measured light shifts of the 741\,nm transition for the two opposite circular polarizations are shown in Fig.\,\ref{fig:figV}(b), together with the spectrum obtained for linearly polarized trapping light as a reference. From these measurements, we obtain differential vector polarizability of $\Delta\alpha_V=-118(2)(23)$\,a.u.
Since the ground-state vector polarizability has not been experimentally determined at 1064\,nm, we use the theoretical value $\alpha_V^g=1.6(15)$\,a.u. obtained from the atomic-structure calculations described in Sec.\,\ref{sub:theory}. We attempted to measure this contribution experimentally \cite{SM} but our experimental resolution appears to be insufficient to reliably resolve its small magnitude.  The resulting excited-state vector polarizability are $\alpha_V^e=-116(2)(23)(15)$\,a.u.
The first uncertainty is statistical, mainly arising from the Lorentzian fits used to determine the resonance frequencies, while the second accounts for systematic effects, dominated by the uncertainty in the trapping beam waist. The third uncertainty arises from the theoretical estimate of the ground-state vector polarizability.

%Therefore, reversing the helicity of the trapping light changes the sign of the vector contribution, while leaving the scalar and tensor contributions unchanged. \gf{NEED TO BE CHANGED WHEN WE HAVE THE GS POL. WITH ERROR 

%Assuming a negligible ground-state vector polarizability \cite{SM}, the excited-state vector polarizability can thus be extracted from the difference between the light shifts measured for the two opposite circular polarizations.

%The measured light shifts of the \SI{741}{\nano\meter} transition for the two opposite circular polarizations are shown in Fig.\,\ref{fig:figV}(b), together with the spectrum obtained for linearly polarized trapping light as a reference. From these measurements, we extract a vector polarizability of $\alpha_V = -118(2)(19)$ a.u. for the \SI{741}{\nano\meter} excited state, while for the \SI{626}{\nano\meter} state we obtain $\alpha_V = -17(0.3)(3)$ a.u. The first uncertainty is statistical, mainly arising from the Lorentzian fits used to determine the resonance frequencies, while the second accounts for systematic effects, dominated by the uncertainty in the trapping beam waist \cite{SM}.}
We applied the same experimental sequence to the \SI{626}{\nano\meter} transition providing, to the best of our knowledge, the first experimental determination of the vector polarizability of the corresponding excited state at \SI{1064}{\nano\meter}. The results are summarized in Table\,\ref{tab:misure}, and the corresponding experimental data are presented in \cite{SM}.

The loss spectra of the \SI{741}{\nano\meter} transition exhibit linewidths larger than $\SI{1}{\mega\hertz} \gg \Gamma_{741}/2\pi \simeq \SI{1.8}{\kilo\hertz}$. Several mechanisms contribute to this broadening, including Doppler broadening, which at a temperature of $\simeq \SI{30}{\micro\kelvin}$ is of the order of \SI{150}{\kilo\hertz}, and power broadening, which can reach several hundred kHz under our experimental conditions. An additional contribution arises from inhomogeneous broadening due to the spatial variation of the differential light shift across the trapped atomic cloud. This effect is reflected in the different linewidths observed in Fig.\,\ref{fig:figV}(b). In particular, the red-shifted resonance exhibits a
larger linewidth, consistent with the larger magnitude
of the differential polarizability and the resulting
enhanced inhomogeneous broadening \cite{JPB08}.

The observed spectral broadening, together with the differential light shifts of some MHz, makes the MHz-level frequency stability of our transfer-cavity locking scheme sufficient for the present spectroscopic measurements. Future implementations of laser cooling on the ultranarrow \SI{741}{\nano\meter} transition would, however, require improved laser stabilization, with a linewidth comparable to or smaller than the natural atomic linewidth. 

%We also note that the red-shifted resonance, corresponding to a deeper trapping potential for the excited state, exhibits a larger linewidth compared to the other resonances. We attribute this behavior to enhanced inhomogeneous broadening arising from the spatial variation of the differential light shift across the atomic sample.

\subsection{Scalar and tensor polarizability}
\begin{figure}[!htbp]
\includegraphics[width=1\linewidth]{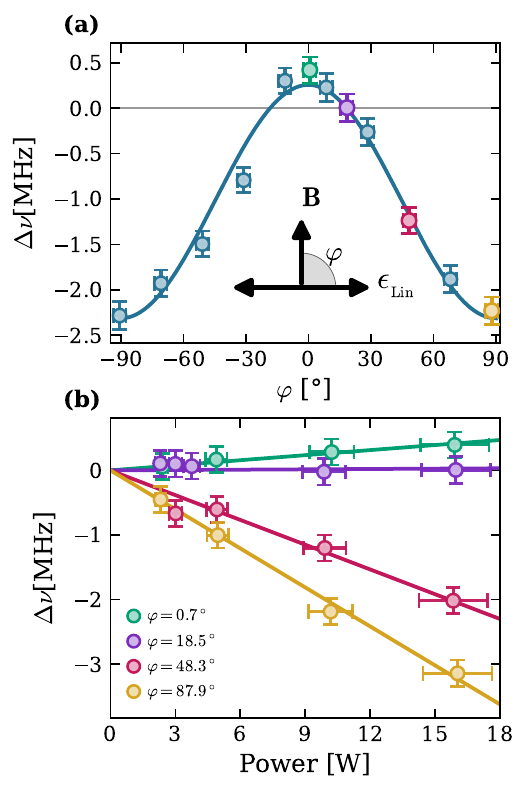}
\caption{\textbf{Tensor polarizability: } %(a) examples of experimental spectra measured for different values of $\varphi$. 
(a) Measured light shifts as a function of $\varphi$ with the power of the trapping laser set to \SI{11}{W}. (b) Light shifts as a function of trapping power, for different $\varphi$. The purple points, at $\varphi=\ang{18.5}$, demonstrate the existence of a magic condition where the light shift is power independent.}
\label{fig:figT}
\end{figure}

%To measure the tensor polarizability, we instead apply a vertical bias magnetic field, $\theta_B=\pi/2$)} of approximately 5G, perpendicular to the propagation direction of the trapping beam. The trapping light is linearly polarized, with a tunable angle $\varphi$ between its polarization direction and the quantization axis defined by the magnetic field (see inset of Fig.\,\ref{fig:figT}). Under these conditions, $\mathcal{V}=0$, and for $|m_{J^a}|=J^a$ Eq.\,\ref{eq:differentialshift}  reduces to
To measure the scalar and tensor polarizabilities, we instead apply a vertical bias magnetic field ($\boldsymbol{b}=\hat{\mathbf{y}}$, $\theta_B=\pi/2$) of approximately 5G, perpendicular to the propagation direction of the trapping beam. The trap is linearly polarized according to Eq.\,\ref{Eq:polLin} (see inset of Fig.\,\ref{fig:figT}). Under these conditions, $\mathcal{V}=0$,  Eq.\,\ref{eq:differentialshift}  reduces to
\begin{equation}
\begin{aligned}
%\Delta\nu(\theta)=
\Delta\nu(\varphi)=
-\frac{I_0}{2hc\epsilon_0}
\left[
\Delta\alpha_S+
%\frac{3\cos^2(\theta)-1}{2}\Delta\alpha_T
\frac{3\cos^2(\varphi)-1}{2}\Delta\alpha_T
\right].
\end{aligned}
\label{eqTens}
\end{equation}

Fig.\,\ref{fig:figT} (a) shows the measured differential light shifts as a function of $\varphi$. By fitting the data with Eq.\,\ref{eqTens}, we extract $\Delta\alpha_S$ and $\Delta\alpha_T$. We then determine the excited-state scalar and tensor polarizabilities, respectively from the knowledge of the ground state polarizabilities \cite{accurate18ravensberger}. For the \SI{741}{\nano\meter} transition, we obtain $\alpha_S^{741}= 212(1)(5)(2)$ and $\alpha_T^{741} = -30(1)(6)(6)$.
As for the vector component, the third uncertainty
arises from the uncertainty in the ground-state
polarizabilities, which in this case are taken from
the experimental results \cite{accurate18ravensberger}.

%The first uncertainty is statistical, the second accounts for systematic effects, primarily arising from uncertainties in the trapping-beam waist and optical power calibration, and the third accounts for uncertainties on the ground state polarizability.

Fig.\,\ref{fig:figT}(a) also reveals the existence of a magic trapping condition: at %$\theta_M
$\varphi_M=\ang{18.5}$, the differential light shift vanishes, and the transition frequency coincides with its free-space value. To further characterize this condition, we measure the transition frequency shift as a function of the trapping intensity. As shown in Fig.\,\ref{fig:figT}(b), at the magic angle, the transition frequency is insensitive to the trapping intensity, as expected for a magic trap. In contrast, away from the magic condition, the differential light shift varies linearly with the trapping intensity, with slopes of opposite signs on either side of the magic angle.

\subsection{Comparison with theoretical results}
\label{sub:theory}
The measured polarizabilities are now compared with values obtained from atomic-structure calculations \cite{dzuba2011dynamic}. The method is the same as in Refs.~\cite{li2017optical, anisotropic18chalopin, bloch2024anisotropic, journeaux26determination}: we use the sum-over-state formula which contains transition energies and transition dipole moments (TDMs) from the states whose polarizabilities are calculated. Those quantities are computed using the semi-empirical method of the Cowan codes \cite{kramida2019}, and extended in Ref.~\cite{lepers2023} in order to fit TDMs with experimental counterparts. In contrast to our previous work, we fit the radial integral $r_\text{6p,5d} = \langle \text{6p} |r| \text{5d} \rangle$ as follows. We take as a reference the experimental reduced TDM between the quasi-degenerate opposite-parity states around 17500~cm$^{-1}$, measured at 7.65~D \cite{seifert2026magnetic}, while we predicted it at 8.16~D \cite{lepers2018a}. Assuming that the TDM is proportional to $r_\text{6p,5d}$, we scale our value by the ratio between TDMs, $7.65/8.16 = 0.938$. Combined with our previous scaling factor of 0.800 of $r_\text{6p,5d}$, it gives a total scaling factor of 0.750 between the \textit{ab initio} and the fitted values. The scaling factors on $r_\text{6s,6p}$ and $r_\text{5d,4f}$, respectively equal to 0.794 and 0.923, are unchanged. We estimate the uncertainties on polarizabilities by plugging in the sum-over-state formula a 12.4~\% relative uncertainty of squared reduced TDMs \cite{li2017optical}.

The measured and calculated polarizabilities, in the ground, 741-nm and 626-nm excited states, are reported in Table\,\ref{tab:misure}. Notably, the vector polarizability of the \SI{741}{\nano\meter} state is significantly larger than that of the \SI{626}{\nano\meter} state, despite their comparable tensor polarizabilities. Our measured tensor polarizability of the \SI{626}{\nano\meter} state is consistent, within experimental uncertainties, with previous results obtained at a nearby trapping wavelength \cite{anisotropic18chalopin}. Regarding the comparison between theory and experiment, the calculated scalar polarizabilities reproduce the experimental values reasonably. But even though their signs match, the calculated vector and tensor polarizabilities are 3 to 6 times larger than experimental ones. That discrepancy may be attributed to the proximity of the trapping wavelength to strong transitions from the excited states (for example at 996 nm), making the calculated polarizabilities particularly sensitive to uncertainties in the corresponding TDM. This point is illustrated in Fig.~\ref{fig:calcPola}.
\begin{table}[!]
\caption{Measured (upper part) and calculated (lower one) polarizability values of the ground state and the excited states associated with the \SI{626}{\nano\meter} and \SI{741}{\nano\meter} transitions.  All the values are in atomic units (a.u.). The ground state polarizabilities are taken from \cite{accurate18ravensberger} while all the other measurements have been obtained within this work. The values in parentheses refer to the uncertainties in the measured values, as detailed in the main text. }
%The values in parentheses refer to the statistical, systematic and independent ground state polarizability uncertainties in the measured values,respectively (see main).}
\label{tab:misure}
\begin{ruledtabular}
\begin{tabular}{lccc}
 & GS & 626 nm & 741 nm \\
\hline
$\alpha^m_S$(a.u.) & 184(2) & 182(1)(1)(2) & 212(1)(5)(2) \\
$\alpha^m_V$(a.u.) & not measured & -15(1)(3)(15) & -116(2)(23)(15) \\
$\alpha^m_T$(a.u.) & 1.7(6) & 16(1)(3)(6) & -30(1)(6)(6) \\
\hline
\hline
$\alpha^t_S$(a.u.) & 193(24) & 132(23) & 270(36) \\
$\alpha^t_V$(a.u.) & 1.6(15) & -101(38) & -320(62) \\
$\alpha^t_T$(a.u.) & 1.5(27) & 61(29) & -108(39) \\
\end{tabular}
\end{ruledtabular}
\end{table}

% The resulting tensor and scalar polarizabilities, together with the vector contribution determined previously, are summarized in Table\,\ref{tab:misure}. Notably, the vector polarizability of the \SI{741}{\nano\meter} excited state is significantly larger than that of the \SI{626}{\nano\meter}  state, despite their comparable tensor polarizabilities. 
%We also report in Table\,\ref{tab:misure} the theoretical expectations for the measured quantities \cite{li2017optical, dzuba2011dynamic}.
%Accurate theoretical predictions of the dynamic polarizability of lanthanide atoms remain challenging due to their complex electronic structure, as highlighted by previous comparisons between experimental measurements and semi-empirical calculations \cite{anisotropic18chalopin, bloch2024anisotropic, becher2018anisotropic, determination2026Journeaux, preti2024blue}. While our measured scalar polarizabilities agree with theoretical predictions, we observe significant discrepancies in the vector and tensor components. Nevertheless, our measurement of the tensor polarizability of the \SI{626}{\nano\meter} excited state is consistent, within experimental uncertainties, with previous results obtained at a nearby trapping wavelength \cite{anisotropic18chalopin}. 

\section{Polarization-engineered triple-magic trapping}
\label{subsec:3M}

\begin{figure}[!htbp]
\includegraphics[width=1\linewidth]{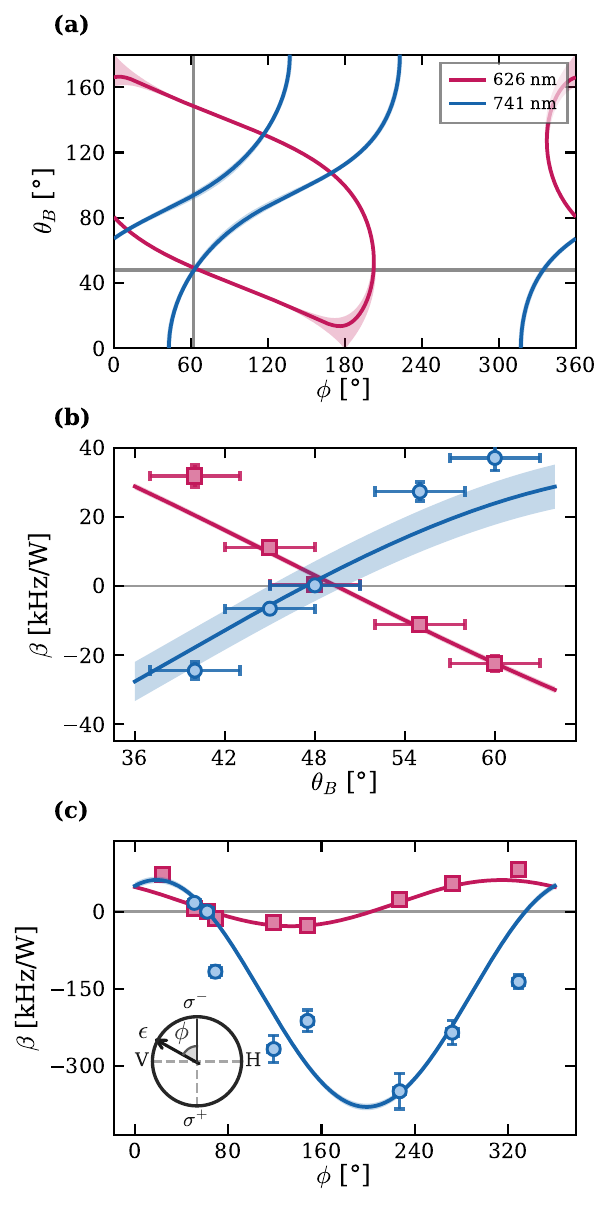}
\caption{
\textbf{Triple-magic trapping condition: } (a) Calculated magic conditions for the two considered transitions in the parameter space described  by $\theta_B$ and $\phi$, using Eq.\,\eqref{eq:eqTriple} and the experimental polarizabilities from Table \ref{tab:misure}.  Experimental measurements of $\beta$ (see main text), as a function of (b) $\theta_B$ for $\phi = \ang{62}$ and (c) $\phi$ for $\theta_B=\ang{48}$. All the theoretical curves are reported with the statistical errors. In (b) and (c) the error bars in the angles are evaluated as follows: for $\theta_B$ we consider the errors in magnetic field calibration \cite{magneticCalibration} and a relative current uncertainty of 1\%. The uncertainty in $\phi$, arising from the polarimeter accuracy, is $\pm 3^\circ$ and is smaller than the marker size.}
\label{fig:figTriple}
\end{figure}
%This is carried out measuring the shift between a $\sigma^+$ and $\sigma^-$ transitions as a function of the external magnetic field. For this measurements we used the \SI{626}{\nano\meter}  transition and we illuminate the atoms in free space.
Although magic trapping conditions can be achieved independently for the \SI{626}{\nano\meter} and \SI{741}{\nano\meter}  transitions, they generally occur at different trapping-light polarizations. Here, we demonstrate that the differential light shifts of both transitions can be simultaneously canceled by jointly controlling the trapping-light polarization and the orientation of the quantization axis. This realizes a triple-magic trapping condition, in which the ground state and the two excited states experience the same optical potential.

Considering elliptically polarized trapping light, with
the polarization vector $\boldsymbol{\epsilon}(\phi)$
defined in Eq.\,\eqref{Eq:polElipt} and the quantization axis oriented as in Eq.\,\eqref{eq:Bfield}, the effective polarizability reduces to:

\begin{align}
\alpha^a(\omega)(\phi,\theta_B) = {}&
\alpha^a_S(\omega)
+
\frac{1}{2}\alpha^a_V(\omega)\cos{\phi}\cos{\theta_B}
\nonumber\\
&+
\frac{1}{2}\alpha^a_T(\omega)\Big( \frac{3}{2}(1+\sin{\phi})\sin^2{\theta_B}-1\Big)
\label{eq:eqTriple}
\end{align}

Using the differential scalar, vector, and tensor polarizabilities independently determined in the preceding sections, we can predict the light shifts of both optical transitions throughout the $(\phi,\theta_B)$ parameter space, without introducing additional adjustable polarizability parameters. We report in Fig.\,\ref{fig:figTriple}(a), the contours highlighting the different magic conditions for variable values of $(\phi,\theta_B)$. The crossings of these lines correspond to triple-magic configurations. Among the four points emerging from such exploration, we have experimentally investigated
%As visible in Fig.\,\ref{fig:figTriple}(a), we identify different of them, but experimentally, we investigate 
the one set at $(\phi\simeq  \ang{62},\theta_B\simeq\ang{48})$.

To test the existence of a triple-magic condition experimentally, we first fix the polarization angle to $\phi\simeq\ang{62}$ and scan $\theta_B$ by varying the vertical magnetic-field component while keeping the field along the trapping-beam axis constant. For each value of $\theta_B$, we measure the differential light shifts of both transitions as a function of the trapping power. We then fit the experimental data with a linear model fit, extracting their slopes $\beta (\theta_B) = \Delta\nu / \Delta P$. The results, shown in Fig.\,\ref{fig:figTriple}(b), agree with the predictions obtained from Eq.\,\eqref{eq:eqTriple}. Near $\theta_B\simeq\ang{48}$, the slopes of both transitions are consistent with zero, confirming that their frequencies are simultaneously insensitive to the trapping-light intensity.

As a complementary test, we fix $\theta_B$ to $\ang{48}$ and vary the polarization angle $\phi$. The results, shown in Fig.\,\ref{fig:figTriple}(c), provide an independent experimental verification of the predicted triple-magic condition. Together, these measurements demonstrate that the independently characterized scalar, vector, and tensor polarizabilities provide a quantitative description of the trapping light shifts and enable controlled realization of a triple-magic configuration for the two optical transitions.

\section{Conclusions and outlook}
\label{sec}
In conclusion, we have characterized the scalar, vector, and tensor polarizabilities of the excited states associated with the \SI{626}{\nano\meter} and \SI{741}{\nano\meter} transitions of Dy at \SI{1064}{\nano\meter}. %By 
Combining control of the trapping-light  polarization and the magnetic-field orientation, we identify a magic condition for the ultranarrow \SI{741}{\nano\meter} transition and demonstrate triple-magic trapping 
for the \SI{741}{\nano\meter}  and narrow \SI{626}{\nano\meter} transitions. The triple-magic configuration is quantitatively
predicted from independently measured differential
polarizabilities, without introducing additional
adjustable parameters.

Our approach is not intrinsically restricted to a specific trapping wavelength, and similar conditions could be realized at other wavelengths and in other atomic species. Interestingly, at \SI{1064}{\nano\meter} the Dy ground-state polarizability is nearly isotropic. Systems exhibiting sizable vector and tensor polarizabilities also in the ground state could provide additional opportunities for engineering differential light shifts, further expanding the versatility of polarization-based quantum control.

The possibility of achieving magic trapping at a widely available wavelength such as \SI{1064}{\nano\meter} opens attractive experimental perspectives, including narrow-line cooling in large optical tweezer arrays \cite{manetsch2025tweezer,Gyger2024continuous,biagioni2025narrow} and efficient cooling of mesoscopic atomic ensembles \cite{ivanov11laser}. More generally, simultaneous magic trapping on two optical transitions offers a promising platform for combining cooling and coherent optical manipulation. In particular, collective spin-wave excitations prepared on one transition could be coherently manipulated through the other, potentially enabling control over their spatial phase profiles and access to collective subradiant states \cite{he2020geometrical}. This could open new opportunities for engineering collective light-matter interactions in trapped atomic ensembles.

%in trapped atomic ensembles.  In particular, such a configuration could provide a platform in which collective spin-wave excitations are generated through one optical transition and subsequently manipulated through the other, offering new opportunities to investigate collective optical effects in confined atomic systems \cite{he2020geometrical}.

\begin{acknowledgments}

We acknowledge support from %Funded by 
the European Union through the ERC SUPERSOLIDS project n.101055319, and from MIUR through the PRIN project DENSE. We acknowledge insightful discussions with Luca Tanzi, Igor Ferrier-Barbut and our colleagues of the Quantum Gases group at LENS. 

Calculations have been performed using HPC resources from the DNUM CCUB (Centre de Calcul de l’Universit\'e de Bourgogne).

\end{acknowledgments}

\newpage
\appendix
\setcounter{figure}{0}
\renewcommand{\thefigure}{A\arabic{figure}}

\section{Time-averaged optical trap}
\begin{figure}[!htbp]
\includegraphics[width=1\linewidth]{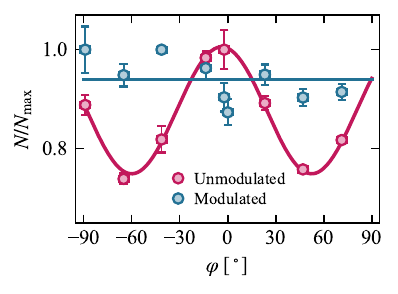}
\caption{Normalized number of trapped atoms as a function of the angle $\varphi$, with and without trap modulation.}
\label{fig:figSM1}
\end{figure}

To further characterize the results presented in the main text, Fig.\,\ref{fig:figSM1} shows the number of atoms loaded into the optical trap as a function of the trapping beam polarization, both with and without trap modulation. For each configuration, the atom number is normalized to its maximum value. We observe a significantly stronger dependence of the loading efficiency on the trap polarization in the absence of modulation. Similarly to the behavior observed for the temperature, we attribute this difference to the time-dependent light shift experienced by the atoms. In the modulated configuration, most of the atoms experience a polarization-dependent light shift only during a fraction of the modulation cycle, thereby reducing the overall sensitivity of the loading efficiency to the trap polarization.

\section{Measurement of the trap waist}

\begin{figure}[!htbp]
    \includegraphics[width=1\linewidth]{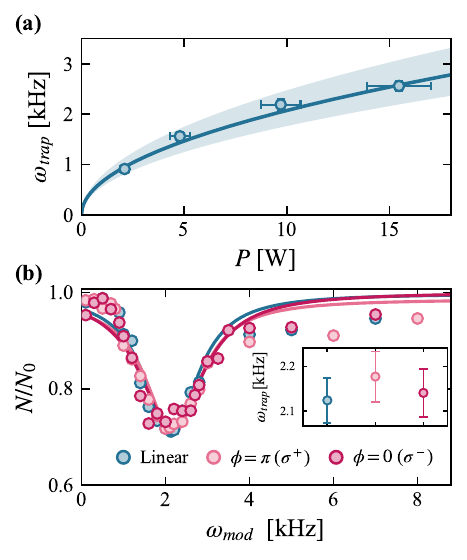}
    \caption{(a) Trapping frequency as a function of trap power. The solid line represents a fit based on the ground-state scalar polarizability, with shaded region representing the uncertainty assiciated with the fitted waist. (b) Normalized atom number as a function of modulation frequency for linear, and the two opposite circular polarizations of the trapping light ($\phi=0$ and $\phi=\pi$).
    Solid lines represent Lorentzian fits to the experimental data. The inset shows the extracted trapping frequency as a function of polarization, with error bars corresponding to the uncertainties from the Lorentzian fits. In (b), the three traps, each with a different polarization, contain roughly the same number of atoms.  }
    \label{fig:figSM2}
\end{figure}
An accurate determination of the atomic polarizabilities requires precise knowledge of the trapping beam waist. In our experiment, we determine this parameter directly from measurements performed on the trapped atoms. Following the loading and compression stages, we apply a sinusoidal modulation to the trap position. Within the harmonic approximation, the resulting time-dependent trapping potential can be written as
\begin{equation}
V(x,t) = \frac{1}{2}m\omega_{\mathrm{trap}}^2[x-x_0(t)]^2,
\end{equation}
where
\begin{equation}
x_0(t)=x_0+dx\sin(\omega_{\mathrm{mod}}t).
\end{equation}
$dx $ is set to be $\simeq \SI{1}{\micro\meter}$, significantly smaller than the expected beam waist. The trapping frequency is determined by scanning the modulation frequency $\omega_{\mathrm{mod}}$. When the modulation frequency approaches the trapping frequency, $\omega_{\mathrm{mod}}\simeq\omega_{\mathrm{trap}}$, resonant excitation of the atomic motion leads to heating and enhanced atom losses, resulting in a reduction of the final trapped atom number. Representative resonance spectra are shown in Fig.\,\ref{fig:figSM2}(b). By measuring the trapping frequency for different trapping powers and knowing the ground-state polarizability \cite{accurate18ravensberger}, we determine the beam waist to be $\SI{24}{\micro\meter}$, as shown in Fig.\,\ref{fig:figSM2}(a). We assign an uncertainty of $\SI{2}{\micro\meter}$ to this value, which encompasses the spread of the experimental data and their error bars. This specific measurement is carried out using a linearly polarized trap, as expected ($\alpha_{S, GS}\gg\alpha_{T, GS}$) we did not observe any significant dependence of the trapping frequency on the trap polarization. 

Extracting the excited-state vector polarizability requires knowledge of the ground-state contribution, which has not been independently measured at \SI{1064}{\nano\meter}. To assess its magnitude, we measure the trapping frequencies for linear and opposite circular polarizations at the same trapping power. The corresponding resonance spectra are shown in Fig.\,\ref{fig:figSM2}(b). Although all measured frequencies are compatible within their uncertainties, they do not exhibit the expected ordering, with the frequency for linear polarization lying between those obtained for opposite circular polarizations. This suggests that systematic fluctuations are larger than the polarization-dependent effect we aim to resolve. For instance, trapping-power fluctuations at the $1\%$ level would induce frequency variations exceeding those expected from the theoretically predicted ground-state vector polarizability. We therefore do not extract a quantitative value from these measurements and instead use the theoretical ground-state vector polarizability reported in Tab.\,\ref{tab:misure} to determine the excited-state contributions.

\section{626 nm Dynamic polarizability}
\begin{figure}[!htbp]
\includegraphics[width=1\linewidth]{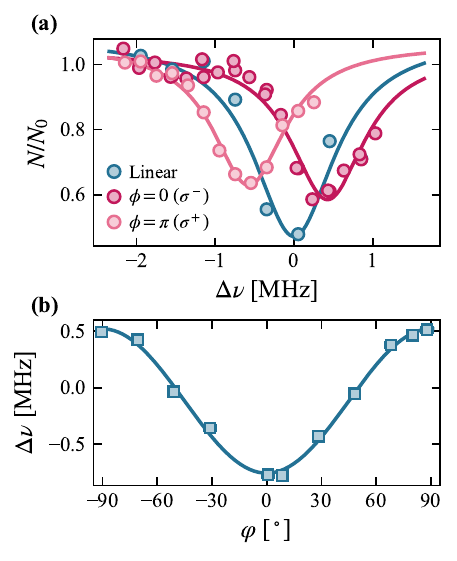}
\caption{\textbf{626 nm:} 
%(a) light shift measured for right and left circularly polarized trap. In this case, the reference $\Delta\nu=0$ is set from a free space measurment.
(a) Light shifts measured for the two opposite circular polarizations of the trapping light ($\phi=0$ and $\phi=\pi$), compared with the linearly polarized case. 
(b) Measured light shift for a linear polarization as a function of $\varphi$, defined as in inset of Fig.\,\ref{fig:figT}. 
In all the measurements the power of the trap is set to \SI{11}{W}.
 }
\label{fig:figSM3}
\end{figure}
For completeness, Fig.\,\ref{fig:figSM3} presents the experimental measurements used to extract the scalar, vector, and tensor polarizabilities of the excited state associated with the \SI{626}{\nano\meter} transition. The corresponding values obtained from the analysis are summarized in Table\,\ref{tab:misure}. The experimental geometries and measurement procedures are identical to those employed for the \SI{741}{\nano\meter} transition, as described in detail in the main text.

\section{Calculated polarizabilities}

\begin{figure*}[]
\includegraphics[width=0.75\linewidth]{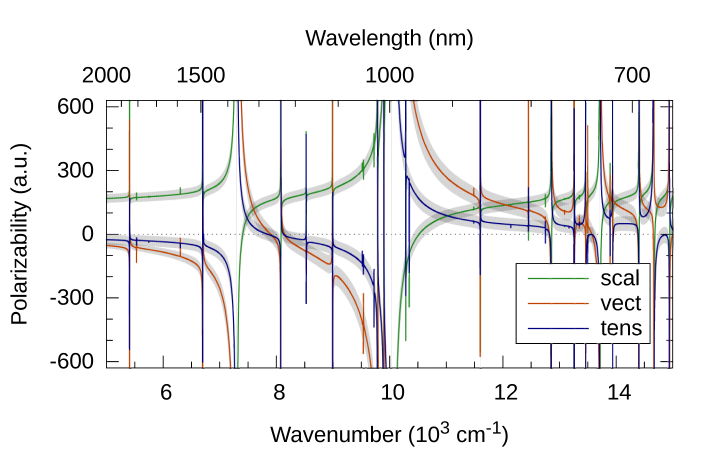}
\caption{
\textbf{Calculated polarizabilities of the 741-nm level: } scalar, vector and tensor values as functions of the trapping wavenumber and wavelength, with their estimated uncertainties as shaded areas.}
\label{fig:calcPola}
\end{figure*}

Figure \ref{fig:calcPola} presents the calculated polarizabilities of the 741-nm excited state, for wavenumbers between 5000 and 15000~cm$^{-1}$. The optical trap of our measurements has a wavelength of 1064~nm, corresponding to 9394~cm$^{-1}$. The shaded regions around the curves are estimates of their uncertainties.

\newpage
\bibliographystyle{apsrev4-2}
%\bibliography{biblio.bib}
\bibliography{biblio}

\begin{thebibliography}{35}
\bibitem [{mag()}]{magneticCalibration}%
  \BibitemOpen
  \href@noop {} {}\bibinfo {note} {This is carried out measuring the shift between a $\sigma^+$ and $\sigma^-$ transitions as a function of the external magnetic field. For this measurements we used the \SI{626}{\nano\meter} transition and we illuminate the atoms in free space.}\BibitemShut {Stop}%
\end{thebibliography}

\end{document}